\pdfoutput=1
\documentclass[12pt]{spieman}  % SPIE journal template, used by Advanced Photonics; 12 pt required
\usepackage{lmodern}
\usepackage{amsmath,amsfonts,amssymb}
\usepackage{graphicx}
\usepackage{setspace}
\usepackage{upgreek}
\usepackage{nicefrac}
\usepackage{tabularx}
\usepackage{multirow}
\usepackage{placeins}

\title{Parallel detection of spatiotemporal photon correlations enables efficient sunlight-driven ghost imaging}

\author[a,b]{Jasvinder Brar}
\author[c,d]{Cheng Li}
\author[e]{Sergei Kulkov}
\author[e,f,g]{Andrei Nomerotski}
\author[a,b,*]{Hanieh Fattahi}
\affil[a]{Max Planck Institute for the Science of Light, 91058 Erlangen, Germany}
\affil[b]{Friedrich-Alexander-Universit\"at Erlangen-N\"urnberg, 91058 Erlangen, Germany}
\affil[c]{Lawrence Berkeley National Laboratory, Berkeley, CA 94720, USA}
\affil[d]{Department of Chemistry, University of California, Berkeley, Berkeley, CA 94720, USA}
\affil[e]{Faculty of Nuclear Sciences and Physical Engineering, Czech Technical University in Prague, 115 19 Prague, Czech Republic}
\affil[f]{Institute of Physics of the Czech Academy of Sciences, 182 00 Prague, Czech Republic}
\affil[g]{Department of Electrical and Computer Engineering, Florida International University, Miami, FL 33174, USA}

\begin{document}
\maketitle

\begin{abstract}
Harnessing sunlight directly for photonic technologies offers a more sustainable alternative to electrically powered laser sources, yet requires efficient photon detection over a broader spatial spectrum. Here, we demonstrate fast ghost imaging using correlated photon pairs generated by sunlight-pumped spontaneous parametric down-conversion (SPDC). By employing a data-driven, single-photon-sensitive camera with nanosecond timing resolution, we simultaneously resolve spatial and temporal photon correlations across the entire field of view, significantly enhancing the efficiency of ghost image reconstruction. At an average pump power of $\sim$300~nW, we obtain a ghost image of a double slit within 160~min, achieving a signal-to-noise ratio of 10.5 and a contrast-to-noise ratio of 4.6. Compared with previous demonstrations of sunlight-pumped SPDC-based ghost imaging, our approach reduces the acquisition time while improving image quality at lower pump powers. Furthermore, the detected photon-pair rate of $\sim$21~Hz per $\upmu$W of pump power is comparable to ghost imaging using laser-pumped SPDC. These results establish sunlight as a viable pump source for correlation-based imaging and pave the way towards photonic quantum technologies with reduced reliance on electrically powered light sources.
\end{abstract}

% 3 to 6 keywords

{\noindent \footnotesize\textbf{*}Hanieh Fattahi, \linkable{hanieh.fattahi@mpl.mpg.de} }

\section{Introduction}

Photon correlations underpin a wide range of imaging and sensing techniques, enabling measurement capabilities beyond those of conventional optical approaches~\cite{Degen2017, Moreau2019, Defienne2024}. Although correlated photon pairs are typically generated through nonlinear optical processes driven by coherent laser sources, the coherence requirements of the pump depend on the nature of the correlations being exploited. In particular, near-field position correlations can be preserved even under highly incoherent pumping, opening the possibility of using natural sunlight for photon-pair-based imaging and sensing. Directly using sunlight for photon-pair generation bypasses intermediate energy conversion steps and offers an alternative to electrically powered laser pumping~\cite{Xing2026, Li2026}. This is particularly relevant to emerging photonic quantum technologies and space-based sensing applications, where power availability and energy efficiency are important considerations~\cite{Auffeves2022, Root2025}.

In photon-pair-based ghost imaging, an image of an object is reconstructed from spatial correlations between the two photons of a pair~\cite{Pittman1995, Strekalov1995, Erkmen2010, Shapiro2012, Padgett2017}. One photon interacts with the object and is detected without spatial resolution (commonly referred to as bucket detection), while its partner is detected with spatial resolution without interacting with the object. The image is reconstructed from spatially resolved coincidence counts. A common method for generating spatially correlated photon pairs is spontaneous parametric down-conversion (SPDC)~\cite{Burnham1970, Walborn2010}. This is a nonlinear optical process in which a high-energy pump photon is converted into two lower-energy photons, referred to as signal and idler. Ghost imaging can also exploit classical spatial intensity correlations in (pseudo-)thermal light~\cite{Bennink2002, Bennink2004, Gatti2004, Valencia2005, Ferri2005, Chen2026}, including natural sunlight~\cite{Liu2014}. However, photon coincidences resulting from thermal statistics scale unfavorably with the background level, limiting the visibility of the reconstructed image at low photon number regimes. In contrast, the strong spatial and temporal correlations of photon pairs generated by SPDC enable high-visibility image reconstruction with a low accidental coincidence background, making this approach particularly advantageous for imaging at low illumination levels~\cite{Gatti2004, OSullivan2010, Morris2015, Moodley2022, Ryan2024}. Spectrally nondegenerate photon pairs further extend these capabilities by allowing samples to be probed at wavelengths for which efficient detection is challenging, while image reconstruction relies on the detection of their partner photons in the visible or near-infrared spectral range~\cite{Lemos2014, Aspden2015, Kalashnikov2016}. Photon correlations have also enabled three-dimensional plenoptic imaging~\cite{DAngelo2016, Pepe2017} and extended ghost imaging to the spectral domain~\cite{Chiuri2023, Chiuri2024}. Extending these capabilities to sunlight-generated photon pairs requires addressing two key challenges: preserving the spatial correlations relevant to image formation under highly incoherent pumping and efficiently detecting the limited photon-pair flux available from sunlight-pumped SPDC.

Recently, Xing et al. demonstrated that sunlight can directly drive SPDC to generate spatially correlated photon pairs, enabling ghost imaging via position correlations of photons~\cite{Xing2026}. However, the limited photon-pair flux available under sunlight pumping makes efficient spatial acquisition particularly important. Conventional raster-scanning approaches employing single-photon avalanche diodes (SPADs) sample one spatial position at a time, limiting the spatial acquisition efficiency to $1/N$ for an image comprising $N$ sequentially sampled pixels~\cite{Pittman1995,Aspden2013}. Although SPAD arrays enable parallel acquisition while maintaining high temporal resolution, their spatial sampling capacity and photon-detection performance remain subject to technological trade-offs~\cite{Defienne2022, Gili2023}. Recent advances in single-photon-sensitive time-stamping cameras enable the simultaneous recording of photon arrival times and positions across a large number of pixels with nanosecond temporal resolution~\cite{Nomerotski2019, Vidyapin2023}. This allows photon-pair coincidences to be identified directly from the recorded detection events without external triggering or sequential spatial scanning. Such cameras have been employed for the characterization of polarization and spatial entanglement~\cite{Ianzano2020, Courme2023, Li2026-Imaging} as well as for quantum light-field microscopy~\cite{Zhang2024}. More recently, their application in laser-pumped quantum ghost imaging has enabled image reconstruction with sub-minute acquisition times~\cite{Mavian2025}.

Here, we demonstrate ghost imaging using photon pairs generated by sunlight-pumped SPDC, enabled by efficient full-field coincidence detection. Employing a data-driven camera with single-photon sensitivity and time-stamping capability, we acquire spatially resolved photon-pair coincidences in parallel across the entire SPDC field with nanosecond temporal resolution, overcoming the acquisition bottleneck associated with raster scanning. At an average pump power of $\sim$300~nW, we reconstruct a ghost image of a double slit within 160~min, achieving a signal-to-noise ratio of 10.5 and a contrast-to-noise ratio of 4.6. This approach offers both improved image quality and a shorter acquisition time compared with raster-scanning measurements using a single-photon detector, which required more than a week of data acquisition \cite{Xing2026}. Furthermore, the detected coincidence rate scales linearly with pump power, with a slope of $(20.7 \pm 0.7)$~Hz per $\upmu$W and a pair yield per unit pump power comparable to laser pumping under the same experimental conditions. These results demonstrate the effectiveness of parallel coincidence detection for imaging with limited photon-pair flux and establish sunlight as a viable pump source for correlation-based imaging, paving the way towards photonic quantum technologies with reduced reliance on electrically powered pump sources.

\section{Experiment}

\begin{figure}[ht]
    \centering
    \includegraphics[width=\linewidth]{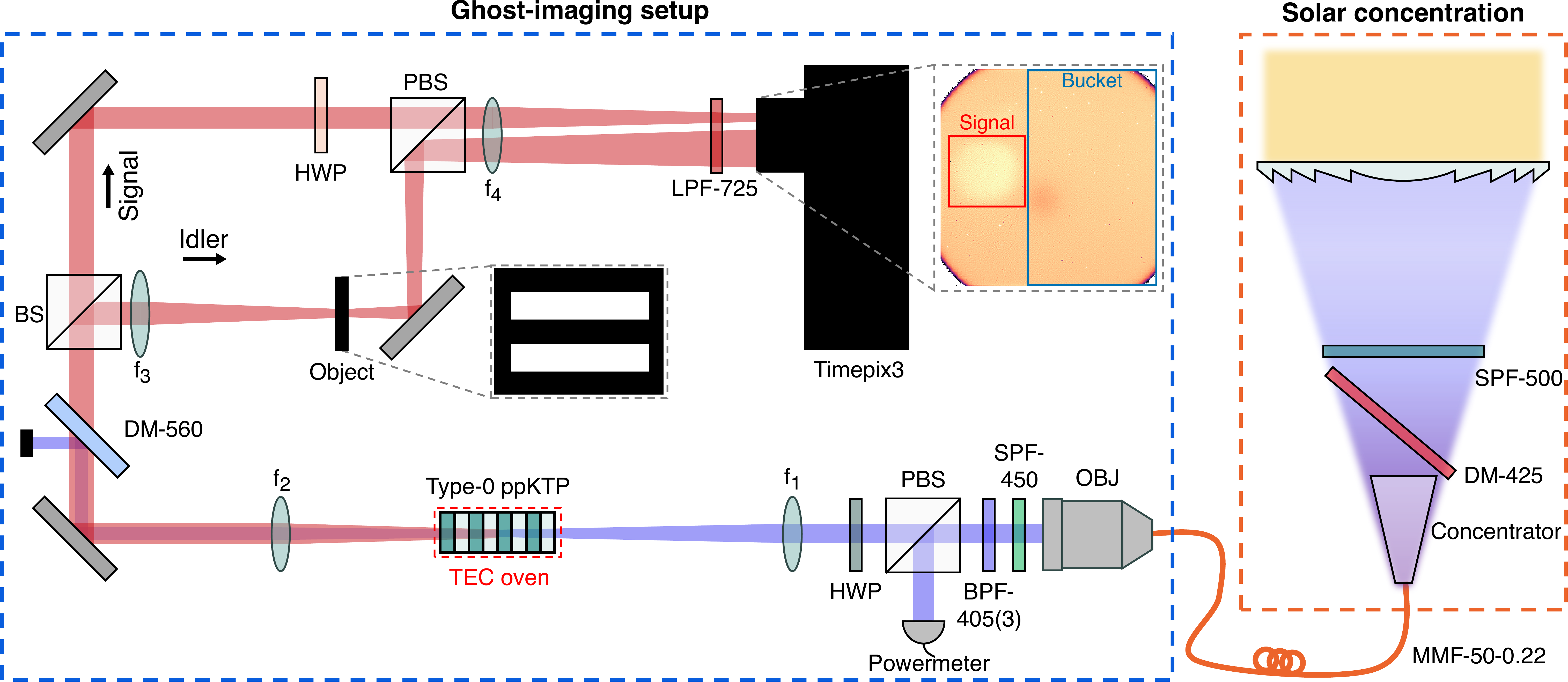}
    \caption{\textbf{Experimental setup.} Sunlight is concentrated, spectrally filtered, and coupled into a multimode fiber (MMF), which guides it to the ghost-imaging setup. The concentrated solar light then pumps a type-0 ppKTP crystal, generating photon pairs by SPDC. A beam splitter (BS) separates the pairs into signal and idler photons. The idler photon passes the object (inset, double slit), placed in the image plane of the crystal (lenses $f_2$, $f_3$). The signal photon is imaged onto the camera (lenses $f_2$,$f_4$). Both photons are recombined at a PBS and detected on the same intensified Timepix3 camera, in the signal and bucket regions, respectively (inset, detector image).}
    \label{Fig: Experimental setup}
\end{figure}

The experimental setup, shown in Fig.~\ref{Fig: Experimental setup}, comprises a solar concentration module and a ghost-imaging setup. Sunlight is collected by a rectangular Fresnel lens with dimensions of 1~m $\times$ 1.4~m and a focal length of 90~cm, which concentrates the incident light into a spot approximately 13~mm in width. The lens is mounted on a high-precision equatorial mount (Celestron CGE Pro) that tracks the apparent motion of the Sun throughout the measurements, maintaining precise alignment of the focused sunlight with the subsequent optical elements.  A series of spectral filters in front of and behind the Fresnel lens removes the longer-wavelength components of the solar spectrum before the light is coupled into the fiber (see Sec.~S1 of the Supplementary Material). A custom-designed conical concentrator~\cite{ConcentratorThesis} then couples the concentrated sunlight into a 5~m long multimode fiber with a core diameter of 50~$\upmu$m and a numerical aperture (NA) of 0.22, which delivers the light to the ghost-imaging setup. To minimize background counts from ambient light, the ghost-imaging setup is housed in a light-tight enclosure beneath a blackout tent adjacent to the solar concentration module. A photograph of the outdoor experimental setup is shown in Fig.~S1 of the Supplementary Material.

At the fiber output, the light is collimated by a microscope objective (OBJ) with $20\times$ magnification and 0.4~NA. Final spectral filtering is performed using a short-pass filter with a cutoff wavelength of 450~nm and a band-pass filter centered at 405~nm with a bandwidth of 3~nm. The resulting spectral bandwidth corresponds to a coherence length of $\lambda^2/\Delta\lambda \approx 55$~$\upmu$m, while the multimode fiber supports approximately 1800 transverse modes at 405~nm. Therefore, the pump remains highly incoherent in both the temporal-spectral and the spatial degree of freedom after the filtering. As sunlight is largely unpolarized, a polarizing beam splitter (PBS) separates it into two orthogonally polarized components of approximately equal power. The transmitted component serves as the pump of SPDC, with its polarization rotated to the vertical direction by a half-wave plate (HWP) to satisfy the phase-matching requirements of the nonlinear crystal. The power of the reflected beam is continuously monitored using a power meter, enabling real-time tracking of the pump power. The linearly polarized sunlight is then focused into the center of the nonlinear crystal by a lens with a focal length of $f_1 = 200$~mm, where the beam has a diameter of $\sim$1~mm and a divergence half-angle of $\sim$11~mrad.

For the nonlinear medium, a 20~mm long type-0 periodically poled potassium titanyl phosphate (ppKTP) crystal with a cross-section of 2~mm $\times$ 2~mm is used. The crystal is held in a temperature-controlled oven to enable collinear type-0 quasi-phase matching for degenerate SPDC from 405~nm to 810~nm, generating down-converted photon pairs that are both vertically polarized ($\mathrm{V} \rightarrow \mathrm{VV}$). After the crystal, the down-converted light is collimated using a lens with a focal length of $f_2 = 75$~mm, and residual pump light is separated by a long-pass dichroic mirror with a cut-on wavelength of 560~nm and directed into a beam dump.

A 50:50 non-polarizing beam splitter (BS) separates the two photons of each pair into two paths. Since the splitting is probabilistic, only photon pairs whose constituent photons leave through different output ports of the BS contribute to the coincidences. We denote the transmitted photons as \textit{signal} and the reflected photons as \textit{idler}. Both signal and idler photons are detected on the same time-stamping camera, in two separate regions of the sensor. The signal region detects photons that do not interact with the object, whereas the bucket region collects photons transmitted through the object (see inset of Fig.~1). A 4$f$ imaging system comprising two lenses with focal lengths $f_2 = f_3 = 75$~mm images the crystal plane onto the object plane with a magnification of $M_\mathrm{i} = f_3/f_2 = 1$. In the signal arm, a HWP rotates the polarization from V to H, so that the signal photon is transmitted and the idler photon is reflected at a second PBS. After the PBS, both the signal and idler photons pass through a common lens of focal length $f_4 = 300$~mm and a long-pass filter with a cut-on wavelength of 725~nm. The filter transmits the full SPDC spectrum while suppressing residual pump and ambient light. The lenses with focal lengths $f_2$ and $f_4$ form a second 4$f$ imaging system that maps the crystal plane onto the signal region of the camera sensor with a magnification of $M_\mathrm{s} = f_4/f_2 = 4$. The idler photons are collected in the bucket region, where they are not spatially resolved.

The imaging relies on the position correlation of the photon pairs: both photons of a pair are generated at the same transverse position in the crystal plane, up to a finite correlation width $\sigma$ set by the phase matching. Since the crystal plane is imaged both onto the object and onto the signal region of the camera, each point $\mathbf{x}_\mathrm{o}$ of the object is mapped onto the point
\begin{equation}
\mathbf{x}_\mathrm{s} = M\,\mathbf{x}_\mathrm{o},
\qquad
M = \frac{M_\mathrm{s}}{M_\mathrm{i}} = \frac{f_4}{f_3} = 4,
\label{eq:magnification}
\end{equation}
in the signal region, where the ghost image appears as the rate of coincidences with the bucket region. For the crystal length $L = 20$~mm and the pump wavelength $\lambda_\mathrm{p} = 405$~nm, the correlation width is
\begin{equation}
\sigma = \sqrt{\frac{\alpha L \lambda_\mathrm{p}}{2\pi}} \approx 24~\upmu\mathrm{m},
\label{eq:correlation_width}
\end{equation}
where $\alpha \approx 0.455$ accounts for the Gaussian approximation of the phase-matching function~\cite{Schneeloch2016, Gao2022}. This correlation width sets the fundamental limit of the spatial resolution of the ghost image: even with ideal imaging optics, a point of the object is imaged onto a spot with a full width at half maximum (FWHM) of $2\sqrt{2\ln 2}\,\sigma \approx 56~\upmu$m in the object plane. Since the position correlation is governed by phase matching in the crystal and is independent of the pump's spatial coherence~\cite{Giese2018, Defienne2019}, imaging the crystal plane preserves it under spatially incoherent sunlight pumping, whereas the pump's angular spread of $\sim$11~mrad would wash out the momentum correlations in the far field~\cite{Zhang:19, Giese2018}. The field of view is set by the pump spot of $\sim$1~mm diameter in the crystal, which forms an image of $\sim$4~mm diameter on the camera.

For detection, we use an intensified Timepix3 camera (Tpx3Cam)~\cite{Fisher-Levine2016, Nomerotski2019, Nomerotski2023}. An image intensifier (Photonis/Exosens Cricket) with a built-in Hi-QE-Red photocathode is placed in front of the Timepix3 optical sensor. An incident photon is converted at the photocathode into a photoelectron, which is amplified by a micro-channel plate and converted into a flash of light at a fast P47 scintillator screen. This amplification provides single-photon sensitivity that the Timepix3 optical camera does not have by itself. A relay lens images the 18~mm diameter output of the intensifier 1:1 onto the Timepix3 sensor consisting of $256 \times 256$ pixels with a pitch of 55~$\upmu$m ($14.1~\mathrm{mm} \times 14.1~\mathrm{mm}$). 
%The overall detection efficiency of such a camera at 810~nm has been measured to be $(7.4 \pm 2)$\,\% and its effective timing resolution, limited by the time walk and the intensifier, has been estimated to be $\sim$7~ns~\cite{Vidyapin2023}. 
In contrast to frame-based cameras, each pixel independently records, in a data-driven mode, the time of arrival (ToA) and time over threshold (ToT) of every hit with a timing resolution of 1.56~ns. 

Each detected photon produces a cluster of neighboring hit pixels in the Timepix3 corresponding to a single photon flash in the intensifier output window. The raw data is processed with the manufacturer's software Luna~\cite{Luna} to sort the hits in time and group them into clusters of adjacent hits within a few 100's~ns of each other. From each cluster, the position of the photon is determined as the ToT-weighted centroid of its pixels, and the cluster time is assigned to the ToA of the brightest pixel in the cluster, corrected for the ToT-dependent time walk~\cite{Vidyapin2023, Zhang2020}.

The photon detection efficiency of such a camera at 810~nm is determined primarily by the photocathode quantum efficiency, equal to about 20\% \cite{Nomerotski2019}. Without incident light, the intensified camera has a $\sim$150~kHz dark count rate across the sensor, primarily due to the thermal photoelectrons from the photocathode. 
%corresponding to an average of $\sim$23~Hz per pixel. This per-pixel DCR is comparable to the 25--1500~Hz present in the widely used silicon single-photon avalanche diodes ~\cite{ExcelitasSPCM}.

The signal and bucket regions are recorded simultaneously, so that the coincidences between signal and idler photons can be identified from their time stamps ~\cite{Li2026-Imaging, Mavian2025}. Since all pixels in the signal region operate concurrently, the spatial information required to reconstruct the entire ghost image is acquired in parallel. In contrast, a raster-scanned single-pixel detector samples one spatial position at a time, resulting in a total acquisition time that increases with the number of sampled image points~\cite{Aspden2013, Xing2026}.

The data were collected under clear-sky conditions during a single morning in 16 consecutive acquisitions of approximately 10~min each, yielding a total integration time of 160~min. Throughout the measurement sequence, all experimental settings remained the same. As the solar irradiance increased towards noon, the pump power incident on the crystal gradually rose from $\sim$200~nW to $\sim$400~nW, with typical fluctuations of $\pm$23~nW within individual acquisitions, as recorded by the power meter. Claude (Anthropic, Opus 5.5) was used to assist in writing and debugging parts of the Python code. All code was reviewed and tested by the authors.

\section{Results and discussion}

%------------------------------ Figure 2 -------------------------------------%

\begin{figure}[ht]
    \centering
    \includegraphics[width=1\textwidth]{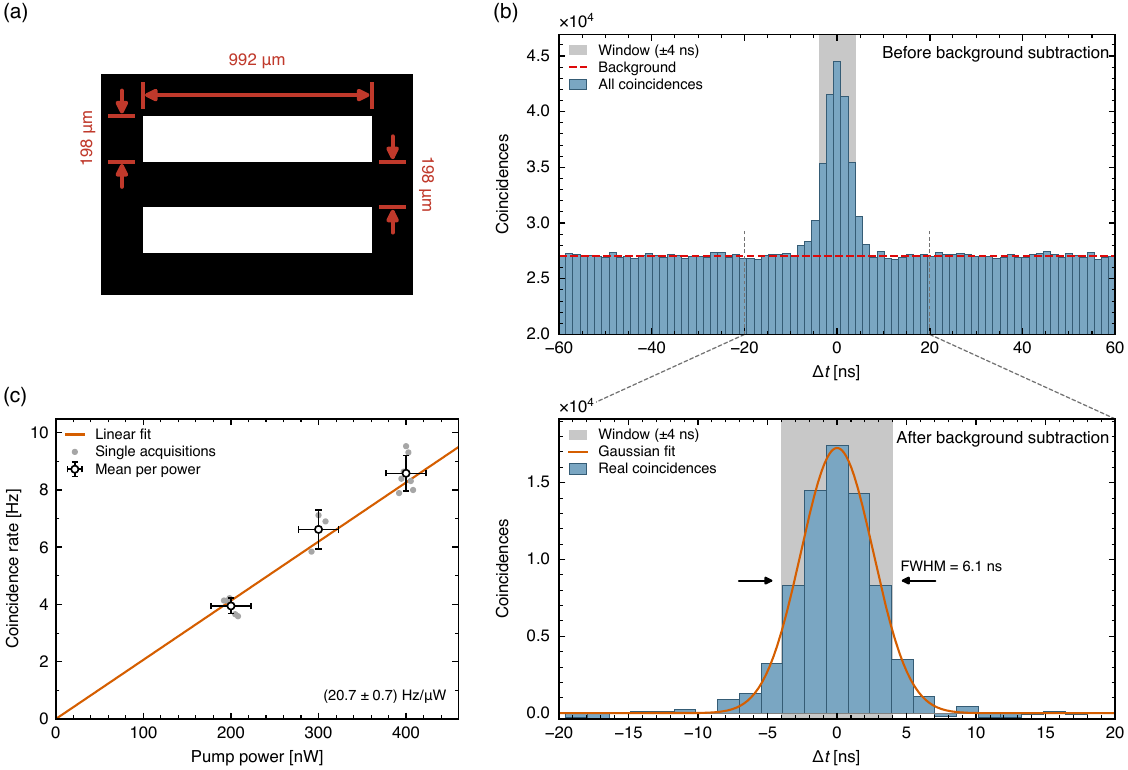}
    \caption{\textbf{Coincidence detection.} (a) Imaged object, a double slit from a USAF resolution target. (b) Coincidence histogram of all 16 acquisitions of 10~min each (160~min in total) combined, as a function of the time delay $\Delta t$ between signal and idler photons, after correction for the detector effects, before (top) and after (bottom) subtraction of the fitted background (red line). The shaded band marks the coincidence window of $\pm$4~ns; the Gaussian fit of the real coincidences has a FWHM of 6.1~ns. (c) Real coincidence rate in the entire signal region vs. pump power. Gray dots are the individual acquisitions, open circles the mean at the respective pump power, and the line is a linear fit. The rate grows in proportion to the pump power, as expected for low-gain SPDC.}
    \label{Fig: Results 1}
\end{figure}

Figure~\ref{Fig: Results 1} summarizes the results of the individual measurements. As the object, we use a double slit from a USAF resolution target (Thorlabs). The target consists of two transparent slits with dimensions 198~$\upmu$m~$\times$~992~$\upmu$m separated by a 198~$\upmu$m gap (Fig.~\ref{Fig: Results 1}(a)). 
For each measurement, we identify the pairs of signal and idler photons that arrive at the camera within a $\pm$4~ns coincidence time window. Before the coincidences are counted, the data are corrected for several detector effects (see Sec.~2 of the Supplementary Material). Summing the coincidence histograms from all 16 acquisitions yields the histogram in the upper panel of Fig.~\ref{Fig: Results 1}(b), which shows the coincidences as a function of the signal–idler time delay $\Delta t$. The accidental coincidence background is estimated from detection events with arrival-time differences of $|\Delta t| > 8$~ns. At these temporal offsets from the coincidence peak at $\Delta t = 0$~ns, contributions from correlated photon pairs are expected to be negligible. The individual histograms and the background model are shown in Sec.~2 of the Supplementary Material. At its maximum, the coincidence peak exceeds the background by $\sim$45\,\%, whereas for thermal light of the same bandwidth the nanosecond timing resolution of the camera would reduce the difference to $\sim$$10^{-5}$. Subtracting the background yields the corrected histogram shown in the lower histogram of Fig.~\ref{Fig: Results 1}(b). The histogram remains flat at approximately zero on both sides of the coincidence peak, with no discernible residual background structure, indicating that the background has been accurately subtracted. The remaining real coincidences form a clear peak at $\Delta t = 0$~ns, showing that signal and idler photons arrive at the camera simultaneously, as expected for the two photons of a pair, which are created at the same time and travel equal path lengths. The time difference peak has a FWHM of 6.1~ns, wider than the 1.56~ns time binning of the Timepix3, owing to contributions to timing jitter of the intensifier and Timepix3 front-end electronics. It is consistent with the effective timing resolution reported previously for this type of camera~\cite{Nomerotski2023, Vidyapin2023}. The coincidence window of $\pm$4~ns used throughout this work contains $\sim$88\,\% of these coincidences.

At pump powers of a few hundred nanowatts, we expect SPDC to operate in the low-gain regime, where each pump photon is converted into a photon pair with a small, constant probability~\cite{Couteau2018}. The pair-generation rate should therefore increase linearly with the pump power. To verify this behavior, Fig.~\ref{Fig: Results 1}(c) shows the rate of real coincidences in the entire signal region for each acquisition as a function of the pump power. Owing to the increasing solar irradiance over the morning, the pump power rose from about 200~nW to 400~nW over the sequence of acquisitions, with an average of about 300~nW. A linear fit yields $(20.7 \pm 0.7)$~Hz per $\upmu$W. The spread of the individual acquisitions around the mean of each power level reflects the fluctuations of the solar irradiance during the measurement, which change the pump power by about $\pm$23~nW within an acquisition. For comparison, we replaced the sunlight with a laser centered at 405~nm with a bandwidth of 0.5~nm and coupled into the same fiber to reconstruct a ghost image under otherwise identical experimental setup and analysis (see Sec.~4 of the Supplementary Material). Accounting for the crystal’s finite phase-matching bandwidth, the sunlight-pumped source achieves a detected photon-pair rate per unit pump power comparable to laser pumping, reaching $\sim$85\% of the laser-pumped value. The remaining difference is attributed to the broader SPDC spectrum produced by broadband sunlight pumping, which extends into spectral regions where the intensifier has lower detection efficiency.

The coincidence rate could be increased through several modifications. Deterministic separation of the photon pairs using a D-shaped mirror in the far field or non-degenerate SPDC with a dichroic mirror would recover the 50\% of pairs lost at the beam splitter. A polarization-independent pumping scheme, for instance using two crossed crystals, would utilize both polarization components of sunlight, doubling the available pump power~\cite{Steinlechner2012}. Furthermore, an image intensifier with a higher quantum efficiency at 810~nm would provide a further gain. Together, these modifications could increase the coincidence rate by approximately an order of magnitude. A longer crystal would increase the pair rate even more, at the cost of a larger correlation width (see Eq.~\ref{eq:correlation_width}) and hence a lower resolution. Additionally, the available pump power is currently limited by the étendue of the multimode fiber (50~$\upmu$m core diameter, NA~0.22) rather than by the size of the Fresnel lens. A fiber with a larger core diameter and numerical aperture, combined with a crystal of larger cross section, would increase the coupled power while remaining compatible with the imaging scheme, since the near-field position correlations are insensitive to the spatial coherence of the pump. A broader phase-matching bandwidth, pump wavelengths closer to the solar spectral maximum, and measurements at higher solar elevations than those in November would further increase the available pump power.

%------------------------------ Figure 3 -------------------------------------%

\begin{figure}[ht]
    \centering
    \includegraphics[width=1\textwidth]{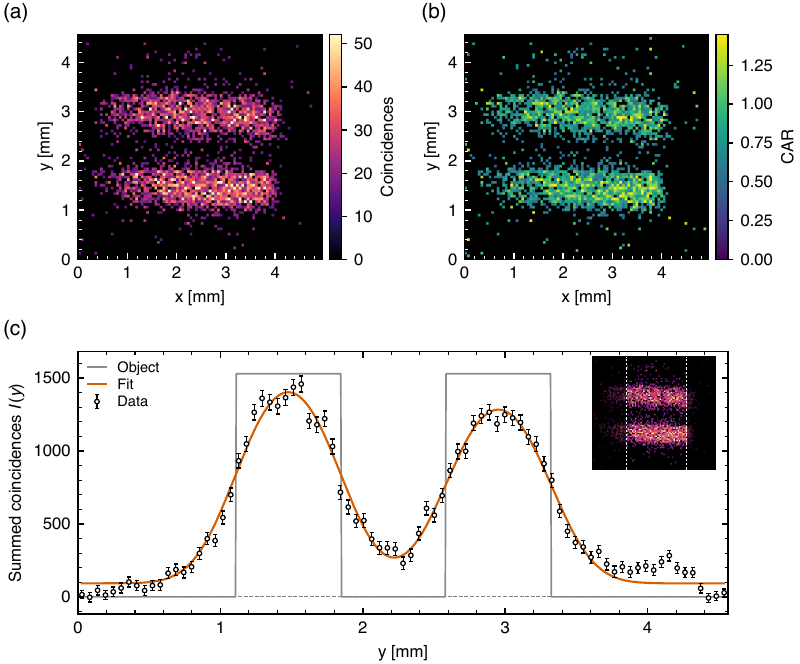}
    \caption{\textbf{Summed ghost image.} (a) Ghost image obtained by summing all 16 acquisitions, showing the background-subtracted coincidences within the coincidence window for each pixel. (b) CAR across the same image, i.e., the number of real coincidences relative to the accidental background within the coincidence window. (c) Tilt-corrected cross section through the two slits of the summed ghost image, obtained by summing the coincidences along the slits over the central part highlighted in the inset. The gray line shows the shape of the real slits. The orange line is a fit of the two slits blurred by the finite image resolution, modeled as two rectangular slits convolved with a Gaussian, with the degree of blurring adjusted to fit the data. Positions are given on the detector, where the object appears magnified by $M =4$.}
    \label{Fig: Results 2}
\end{figure}

Figure~\ref{Fig: Results 2} depicts the results of summing all 16 acquisitions. For each acquisition, the remaining coincidences are assigned to the position of their signal photon. After summing the individual images, the summed ghost image shown in Fig.~\ref{Fig: Results 2}(a) results in the detector plane. A total of $\sim$62\,700 coincidences are acquired, with both slits being clearly resolved and the gap between them being visible as a region of reduced signal. With the magnification of $M = 4$ [Eq.~(\ref{eq:magnification})], the slits of 198~$\upmu$m $\times$ 992~$\upmu$m appear as 0.8~mm $\times$ 4.0~mm on the detector. Their length is thus comparable to the field of view of $\sim$4~mm, given by the pump spot of $\sim$1~mm diameter in the crystal, imaged onto the camera with $M_\mathrm{s} = 4$. As a consequence, the slits fade out towards their ends.

Figure~\ref{Fig: Results 2}(b) shows the corresponding coincidence-to-accidental ratio (CAR). True coincidences occur only where the object transmits the idler photon, whereas accidental coincidences are distributed across the illuminated region. The CAR therefore reproduces the object, reaching 0.8-1.4 within the slits and falling towards zero in the opaque regions and near the edges of the illuminated area. These values indicate a substantial accidental background, consistent with Fig.~\ref{Fig: Results 1}(b). Integrated over the entire image, the ratio of true to accidental coincidences is 0.33. At pump powers of a few hundred nanowatts, the average rate over the whole image is $\sim$6.5~Hz of true coincidences. Meanwhile, the camera's large detection area and the coincidence window of several nanoseconds result in a comparatively high accidental coincidence rate. Nevertheless, subtracting this background recovers the image of the object with high contrast, as shown in Fig.~\ref{Fig: Results 2}(a).

To evaluate the resolution, Fig.~\ref{Fig: Results 2}(c) shows the cross section through the double slit. It is obtained by summing the coincidences of the summed image from Fig.~\ref{Fig: Results 2}(a) along the slits, after correcting for a small 3.4$^\circ$ tilt. To distinguish the contribution of the object geometry from the blurring introduced by the imaging system, we model the measured profile using the known dimensions of the object, as two rectangular slits convolved with a Gaussian point-spread function (PSF) of width $\sigma_\mathrm{PSF}$ (see Sec.~3 of the Supplementary Material). In this way, the fit yields the slit width on the detector and the resolution $\sigma_\mathrm{PSF}$ as separate parameters, which a purely empirical fit using, for example, two Gaussian peaks would not provide.

The fit yields a FWHM of the point-spread function of $(152 \pm 4)\,\upmu\mathrm{m}$ in the object plane. Accordingly, the $198\,\upmu\mathrm{m}$ wide gap between the slits is partially resolved, with a visibility of $V = 0.67$. The position correlation of the photon pairs alone would correspond to a FWHM of about 56~$\upmu$m. The measured PSF is nearly three times broader, suggesting that the spatial resolution is limited by residual defocus and chromatic aberrations in the imaging optics arising from the broadband nature of the photon pairs, as well as by the increased position-correlation width associated with the crystal length. The spatial resolution could therefore be improved by employing imaging optics with better aberration correction, more precisely positioning the object and the camera in their respective image planes, and reducing the crystal length. Together, these refinements will enable finer spatial structures to be resolved and extend ghost imaging to objects with more intricate spatial features.

%------------------------------ Figure 4 -------------------------------------%

\begin{figure}[ht]
    \centering
    \includegraphics[width=1\linewidth]{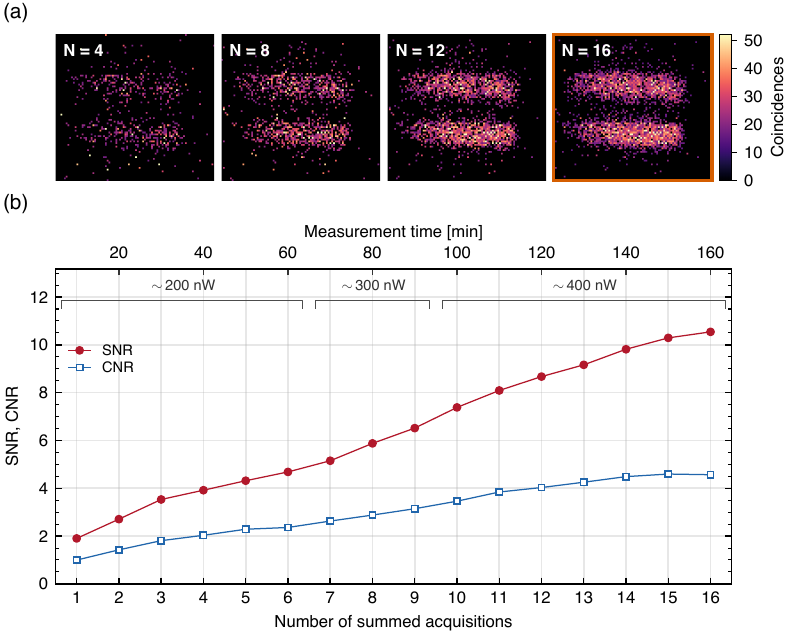}
    \caption{\textbf{Image quality.} (a) Ghost images obtained by summing the first $N$ = 4, 8, 12 and 16 measurements. The image framed in orange ($N = 16$) corresponds to the full data set and is identical to the ghost image in Fig.~\ref{Fig: Results 2}(a). (b) Signal-to-noise ratio (SNR) and contrast-to-noise ratio (CNR) of the ghost image as a function of the number of summed acquisitions (bottom) and the corresponding measurement time (top). The brackets indicate the pump power during the respective acquisitions.}
    \label{Fig: Results 3}
\end{figure}

Figure~\ref{Fig: Results 3} shows how the image quality develops as more acquisitions are combined. Each of the 16 individual acquisitions contains only $\sim$2200 to $\sim$5700 coincidences distributed across the entire image area, resulting in statistical noise (see Fig.~S4 of the Supplementary Material). Nevertheless, both slits are recognizable and become increasingly well resolved with increasing pump power. Figure~\ref{Fig: Results 3}(a) shows the ghost images obtained by summing the first $N$ acquisitions, for $N = 4$, 8, 12 and 16, where the image for $N = 16$ contains the full data set and corresponds to the ghost image in Fig.~\ref{Fig: Results 2}(a). As more acquisitions are summed, the slits emerge increasingly clearly from the noise. The number of coincidences per acquisition is mainly limited by the pump power and the pair-detection efficiency, both of which can be improved, as discussed above.

To quantify the quality of the reconstructed ghost image, we evaluate the signal-to-noise ratio (SNR) and the contrast-to-noise ratio (CNR) on blocks of $3 \times 3$ pixels (see Sec.~3 of the Supplementary Material). The SNR quantifies how well the transmitted signal can be distinguished from statistical noise, while the CNR describes how clearly the slits can be distinguished from the opaque parts of the object.

Figure~\ref{Fig: Results 3}(b) shows the evolution of both quantities as more acquisitions are combined, with the corresponding measurement time indicated on the top axis. The SNR increases from 1.9 after a single acquisition of 10~min at 200~nW to 10.5 after the full measurement time of 160~min. This improvement is consistent with the expected square-root dependence of the SNR on the accumulated number of coincidences for a measurement limited by counting statistics~\cite{Meda2017}. The later acquisitions contribute more coincidences owing to the increasing pump power. The CNR increases from 1.0 to 4.6, but the improvement is slower. This is because the CNR, unlike the SNR, is also sensitive to spatial variations in the image, such as non-uniform illumination and blurring at the slit edges. While statistical noise decreases with increasing integration time, these spatial variations remain. Consequently, the CNR is expected to approach a limit determined by the image structure rather than by counting statistics.

\section{Conclusion}\label{Sec: Conclusion/Outlook}

In this work, we have demonstrated full-field ghost imaging using spatially correlated photon pairs generated by sunlight-pumped SPDC. By employing a data-driven camera with single-photon sensitivity and time-stamping capability, we simultaneously resolved the position correlations of all photon pairs across the entire field of view, enabling fast reconstruction of a ghost image of a double slit with a high SNR and CNR. Specifically, we obtained these results with 160~min of acquisition at a pump power of a few hundred nanowatts. In total, we obtained $\sim$62\,700 real coincidences at an average rate of $\sim$6.5~Hz for the whole image area. This rate increases linearly with the pump power with a slope of $(20.7 \pm 0.7)$~Hz per $\upmu$W, consistent with SPDC in the low-gain regime. Under otherwise identical experimental conditions, sunlight-pumped ghost imaging achieves a detected photon-pair yield per unit pump power comparable to that obtained with laser pumping (see Fig.~S5 and Table~S1 of the Supplementary Material). These results demonstrate that highly incoherent sunlight can serve as an effective alternative to laser illumination for SPDC-based ghost imaging.

At an average pump power of $\sim$300~nW, we reconstructed a $\sim85 \times 85$-pixel ghost image within 160~min, achieving an SNR of 10.5 and a CNR of 4.6. Our approach, which employs parallel detection of full-field photon correlation, represents a substantial advance over the previous demonstration of sunlight-driven ghost imaging based on raster scanning~\cite{Xing2026}, in which a $23 \times 23$-pixel image was reconstructed over a period of 10 days, with approximately 6 hours of acquisition per day and pump powers of up to $\sim$3~$\upmu$W, yielding an SNR of 5.4 and a CNR of 3.0. In contrast, our scheme has reached a similar imaging quality after only 90~min of acquisition. These results highlight the advantage of parallel coincidence detection over raster scanning, enabling the reconstruction of a higher-quality ghost image with approximately 14 times as many pixels, while reducing the acquisition time by a factor of approximately 23 and operating at an average pump power one order of magnitude below the previously reported values.

Improved correction of imaging arrangements could bring the current spatial resolution of $\sim$152~$\upmu$m closer to the fundamental limit of 56~$\upmu$m, with a shorter crystal offering the prospect of even finer resolution. While the present work demonstrates amplitude-only ghost imaging, the approach could be extended to the simultaneous reconstruction of amplitude and phase images by exploiting polarization entanglement between the spatially correlated photons~\cite{Defienne2021}. This possibility is supported by recent demonstrations of polarization-entangled photon-pair generation via SPDC pumped by incoherent light sources, including light-emitting diodes (LEDs) and sunlight~\cite{Li2023, Zhang2023LED, Li2025, Li2026}.

The acquisition time and overall image quality can be improved through technical optimizations to the experimental setup. For instance, deterministic separation of the photon pairs using dichroic or D-shaped mirrors could double the coincidence rate. Furthermore, optimizing the sunlight delivery system to better match the étendue of the concentrated sunlight and taking advantage of the higher solar elevation during summer could further increase the available pump power. Together, these improvements could further reduce the acquisition time for sunlight-driven ghost imaging, making it increasingly practical for imaging~\cite{GilaberteBasset2019, Genovese2016}  and sensing applications~\cite{Zheng2020, Hu2020}. Harnessing naturally available incoherent light sources could reduce the reliance of photonic technologies on electrically powered lasers~\cite{Auffeves2022}, thereby broadening their applicability in remote and resource-limited environments. Finally, since this approach does not require pump coherence, it can use any suitable light source, such as LEDs, opening a route toward laser-free, correlation-based quantum microscopy~\cite{Samantaray2017} and spectroscopy~\cite{Mukamel2020}.
\subsection*{Disclosures}
The authors declare no conflicts of interest.

\subsection*{Code, Data, and Materials Availability}
The data supporting the findings of this study are available from the corresponding author upon reasonable request.

\subsection*{Acknowledgments}
This research was supported by funding from the Max Planck Society and the Czech Science Foundation (GACR) under Project No. 25-15534M. We thank Prof. Reinhard Kienberger for kindly providing access to some of the experimental equipment. Claude was used to assist in editing the manuscript.

%%%%%%%%%%%%%%%%%%%%%%%%%%  references  %%%%%%%%%%%%%%%%%%%%%%%%%%
\bibliographystyle{spiejour}   % SPIE reference style
\bibliography{references}      % the same .bib file as the Optica version

% captions repeated at the end, as required by the SPIE template (list of figures removed for arXiv)

%%%%%%%%%%%%%%%%%%%%%%%%%%  Supplementary Material  %%%%%%%%%%%%%%%%%%%%%%%%%%
\clearpage
% needs spieman.cls and spiejour.bst (project root)
% numbering of the supplementary figures, tables and equations: Fig. S1, Table S1, Eq. (S1)
\setcounter{section}{0}\setcounter{figure}{0}\setcounter{table}{0}\setcounter{equation}{0}
\renewcommand{\thesection}{S\arabic{section}}
\renewcommand{\thefigure}{S\arabic{figure}}
\renewcommand{\thetable}{S\arabic{table}}
\renewcommand{\theequation}{S\arabic{equation}}

\begin{center}
{\Large\bfseries Supplementary Material: Parallel detection of spatiotemporal photon correlations enables efficient sunlight-driven ghost imaging\par}
\vspace{2ex}
{\large Jasvinder Brar\textsuperscript{a,b}, Cheng Li\textsuperscript{c,d}, Sergei Kulkov\textsuperscript{e}, Andrei Nomerotski\textsuperscript{e,f,g}, Hanieh Fattahi\textsuperscript{a,b,*}\par}
\vspace{1ex}
{\small
\textsuperscript{a}Max Planck Institute for the Science of Light, 91058 Erlangen, Germany\\
\textsuperscript{b}Friedrich-Alexander-Universit\"at Erlangen-N\"urnberg, 91058 Erlangen, Germany\\
\textsuperscript{c}Lawrence Berkeley National Laboratory, Berkeley, CA 94720, USA\\
\textsuperscript{d}Department of Chemistry, University of California, Berkeley, Berkeley, CA 94720, USA\\
\textsuperscript{e}Faculty of Nuclear Sciences and Physical Engineering, Czech Technical University in Prague, 115 19 Prague, Czech Republic\\
\textsuperscript{f}Institute of Physics of the Czech Academy of Sciences, 182 00 Prague, Czech Republic\\
\textsuperscript{g}Department of Electrical and Computer Engineering, Florida International University, Miami, FL 33174, USA\par}
\end{center}

{\noindent \footnotesize\textbf{*}Hanieh Fattahi, \linkable{hanieh.fattahi@mpl.mpg.de}\par}
\vspace{3ex}

\noindent This part provides details on the outdoor setup used to collect the sunlight and on the analysis of the time-stamped camera data, including the clustering of the pixel hits, the extraction of the coincidences between signal and idler photons, and the comparison between the laser and sunlight as a pump source.

%%%%%%%%%%%%%%%%%%%%%%%%%%  S1: outdoor setup  %%%%%%%%%%%%%%%%%%%%%%%%%%
\section{Outdoor setup}\label{sec: outdoor setup}

%------------------------------ Figure S1 -------------------------------------%
\begin{figure}[htbp]
    \centering
    \includegraphics[width=\textwidth]{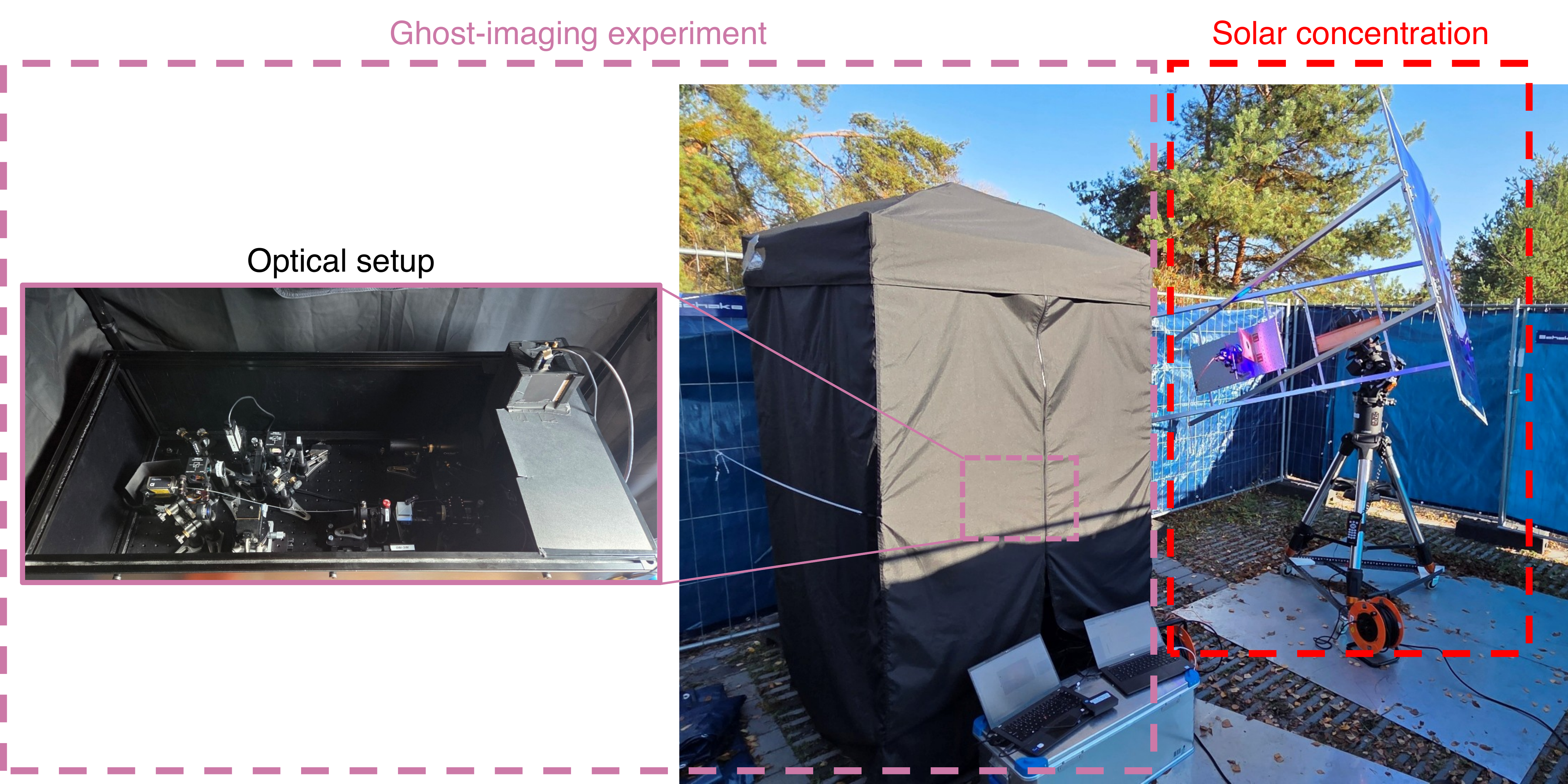}
    \caption{\textbf{Photograph of the outdoor setup.} Sunlight is collected by the solar concentration unit (red), mounted on a sun-tracking equatorial mount, and guided by an optical fiber into the tent housing the ghost-imaging setup (pink). Inset: optical setup inside the light-tight enclosure in the tent.}
    \label{Fig: S1}
\end{figure}

All measurements were performed under clear-sky conditions in November at the Max Planck Institute for the Science of Light in Erlangen, Germany (49.59$^\circ$\,N, 11.01$^\circ$\,E). Figure~\ref{Fig: S1} shows a photograph of the experimental arrangement in an enclosed outdoor area on site. It consists of two separate units, the solar concentration module and the ghost-imaging setup, connected only by the multimode fiber that delivers the filtered sunlight.

The solar concentration module is based on the design employed in our previous demonstration of sunlight-pumped polarization entanglement, whose design and characterization are described in detail in Supplement~1 of Ref.~\cite{Li2026} and in Ref.~\cite{ConcentratorThesis}. The Fresnel lens, the spectral filters, the conical concentrator, and the fiber input are mounted on a common frame on the equatorial mount (Celestron CGE Pro), which tracks the sun during the measurements. The spectral filtering on the solar concentration module consists of three stages. Commercially available colored filter sheets (Roscolux) in front of the Fresnel lens transmit the shorter-wavelength part of the solar spectrum while suppressing longer wavelengths. Behind the Fresnel lens, a short-pass filter with a cutoff wavelength of 500~nm and a dichroic mirror that transmits wavelengths below 425~nm narrow the spectrum further before the light is coupled into the multimode fiber. Since the tracking accuracy of the mount is limited to 9~arcseconds, the alignment of the focal spot onto the concentrator was readjusted manually every $\sim$10~min between the acquisitions. Over the course of the measurements from $\sim$9:30 to $\sim$12:30~CET, the solar elevation increased from $\sim$14$^\circ$ to its daily maximum of $\sim$22$^\circ$ around noon. At such low elevations, the sunlight traverses about 2.7 times the atmospheric path length of overhead sun, compared with only $\sim$1.1 at the maximum summer elevation of $\sim$64$^\circ$ in Erlangen, which reduces the available pump power, particularly at short wavelengths around 405~nm.

The ghost-imaging setup is positioned next to the solar concentration module, with their separation constrained by the 5~m length of the multimode fiber. All optical components are mounted on an optical breadboard and housed within a light-tight enclosure (inset of Fig.~\ref{Fig: S1}). To further suppress ambient light, the enclosure is covered with a black sheet and placed inside a blackout tent, shielding the single-photon detection from daylight. The multimode fiber is routed into the tent through a small opening at its base. With this arrangement, the dark count rate of the camera was approximately 150~kHz. During the measurements, the ambient temperature ranged from $-1$~$^\circ$C in the morning to 2~$^\circ$C at noon, while the nonlinear crystal was maintained at a constant temperature of 35.3~$^\circ$C to ensure stable phase-matching conditions. The absence of wind ensured the mechanical stability of the solar concentration module, enabling stable coupling of sunlight into the multimode fiber throughout the acquisitions. The measurements were terminated around noon due to increasing cloud coverage, which prevented continuous solar pumping.

%%%%%%%%%%%%%%%%%%%%%%%%%%  S2: data analysis  %%%%%%%%%%%%%%%%%%%%%%%%%%
\section{Data analysis}\label{sec: data analysis}

The raw data recorded during each acquisition comprise individual pixel hits of the Timepix3 sensor, each containing the pixel coordinates, time of arrival (ToA), and time over threshold (ToT). The data processing is performed in three stages. First, pixel hits originating from the same photon detection event are grouped into clusters. Second, coincidences between signal and idler photons are identified based on their arrival times. Finally, the identified coincidences are mapped onto the spatial coordinates of the corresponding signal photons to reconstruct the ghost image. The processing parameters were kept identical across all 16 acquisitions. Additional corrections were applied to account for known detector artifacts, including cluster fragmentation, afterpulsing, cross-talk between regions of the sensor, the time walk of the pixels, and a systematic timing offset affecting a subset of pixel columns.

Since each photon detected by the intensified camera produces a flash of light on the P47 scintillator screen that covers several pixels, the pixel hits are first grouped into clusters with the manufacturer's software Luna~\cite{Luna}, using a spatial window of 1~pixel and a temporal window of 100~ns. The position of each photon is determined as the ToT-weighted centroid of its cluster, and its arrival time is corrected for the ToT-dependent time walk of the pixels~\cite{Vidyapin2023, Zhang2020}. Clusters with a total ToT below 100~ns or fewer than 3~pixels are discarded, as they predominantly originate from noisy pixels rather than from detected photons.

The remaining photon detections are assigned to the signal and bucket regions of the sensor, and potential photon pairs are identified based on the time difference between signal and bucket detection events. A minimum ToT of 600~ns is used to select detection events with more reliable timing information. The extraction of the coincidences from the resulting time-difference histograms, including the estimation of the accidental background within 4-60~ns on either side of the coincidence peak, is described in Section~\ref{sec: coincidence extraction}.

\subsection{Coincidence extraction}\label{sec: coincidence extraction}

%------------------------------ Figure S2 -------------------------------------%
\begin{figure}[ht]
    \centering
    \includegraphics[width=\textwidth]{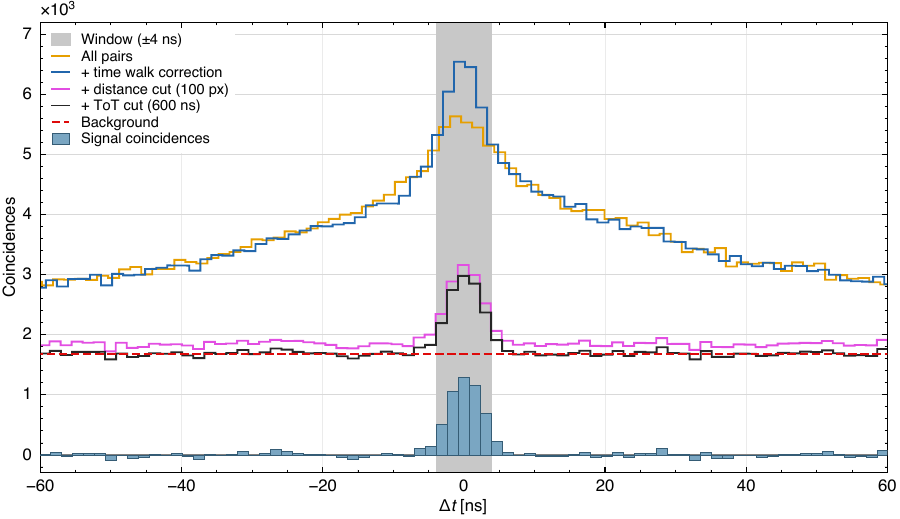}
    \caption{\textbf{Coincidence histogram reconstruction.} Coincidence histogram of a single acquisition after each selection step, together with the fitted background (dashed) and signal coincidences after background subtraction (bars). All curves already include the cluster selection. The grey band marks the coincidence window of $\pm4$~ns.}
    \label{Fig: S2}
\end{figure}

For each acquisition, the time differences $\Delta t$ between all signal and bucket photons within $\pm$60~ns are collected in a histogram with the 1.56~ns time binning of the camera. Figure~\ref{Fig: S2} shows this histogram for a single acquisition after each step of the selection. Without any selection, the coincidence peak is broad and lies on a large background of accidental coincidences. The correction of the time walk improves the resolution and, therefore, narrows the peak. The removal of detector artifacts and the requirement of a ToT above 600~ns for both photons reduce the background further, while retaining most of the real coincidences. A minimum separation of 100 pixels (distance cut) between signal and bucket photons additionally suppresses cross-talk between the two regions, which removes the exponential tails around $\Delta t = 0$.

The accidental background arises from random coincidences between uncorrelated photons and forms a constant level in the histogram. This level is estimated by fitting the histogram in the ranges from 4 to 60~ns on both sides of the coincidence peak, where contributions from correlated photon pairs are negligible, and extended under the peak. This background carries no image information.

The number of real coincidences of an acquisition is obtained by subtracting the integral of the background from the number of coincidences $N_\mathrm{win}$ within the coincidence window,
\begin{equation}
N_\mathrm{real} = N_\mathrm{win} - \frac{1}{\delta}\int_{- w}^{+ w} B(\Delta t)\,\mathrm{d}\Delta t,
\label{eq:real_coincidences}
\end{equation}
where $\delta = 1.56$~ns is the bin width and $w = 4$~ns the half-width of the coincidence window. The uncertainty of $N_\mathrm{real}$ accounts for the Poisson noise of the detected coincidences and the uncertainty of the fitted background.

%------------------------------ Figure S3 -------------------------------------%
\begin{figure}[ht]
    \centering
    \includegraphics[width=\textwidth]{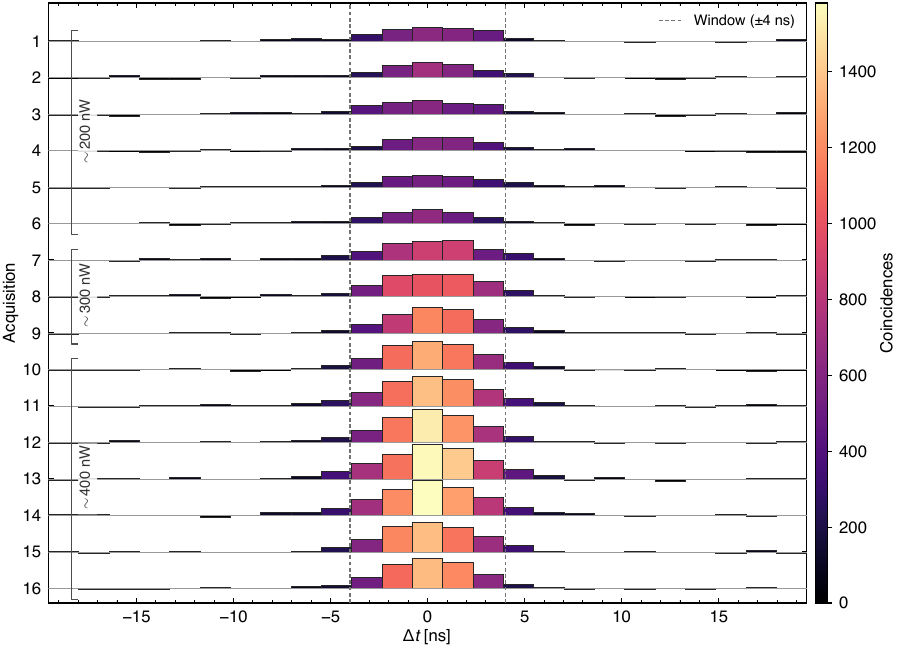}
    \caption{\textbf{Coincidence histograms of the individual acquisitions.} Coincidence histograms of the 16 acquisitions of 10~min each after subtraction of their individual background models, each centred on its own peak and shown in the order of acquisition. The colour of each bin gives its number of coincidences. The pump power increased from about 200~nW to 400~nW throughout the measurement session. The dashed lines mark the coincidence window of $\pm4$~ns.}
    \label{Fig: S3}
\end{figure}

Each of these histograms is summed to obtain the summed coincidence histogram shown in the main text. The peak position is determined from a fit of a Gaussian to the summed histogram within $\pm$12~ns of the peak. It has a full width at half maximum (FWHM) of 6.1~ns, wider than the 1.56~ns time binning of the Timepix3. This broadening results from the timing jitter of the intensified camera, in particular the residual ToT-dependent time walk of the pixels and the response of the image intensifier, which adds up for the independent detections of signal and idler photon. It is consistent with the effective timing resolution of $\sim$7~ns reported for this type of camera~\cite{Vidyapin2023}. The coincidence window contains $\sim$88\,\% of the real coincidences and was chosen as a trade-off between collecting most of the real coincidences and limiting accidental counts. Figure~\ref{Fig: S3} shows the background-subtracted histograms of all 16 acquisitions. The number of real coincidences per acquisition ranges from $\sim$2\,200 to $\sim$5\,700 and increases with the pump power.

\subsection{Image reconstruction}\label{app: image reconstruction}

\begin{figure}[ht]
    \centering
    \includegraphics[width=\linewidth]{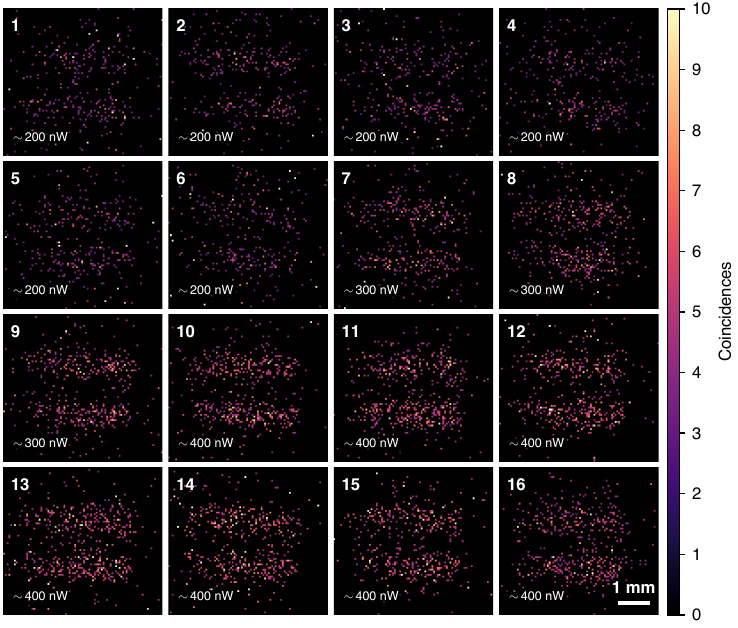}
    \caption{\textbf{Ghost images of the individual acquisitions.} Real coincidences per pixel for each of the 16 acquisitions of 10~min, shown in the order of acquisition and reconstructed with the same analysis settings. The pump power increased from about 200~nW to 400~nW over the sequence. Positions are given on the detector; scale bar: 1~mm.}
    \label{Fig: S4}
\end{figure}

Following the coincidence extraction described above, the ghost image is reconstructed from the background-subtracted coincidence contribution using the positions of the signal photons. Figure~\ref{Fig: S4} shows the resulting images for the individual acquisitions. Each contains $\sim$2\,200 to $\sim$5\,700 real coincidences, with the number increasing with pump power. The two slits can already be recognized in the individual images and become more clearly visible at higher pump powers. The images of all 16 acquisitions are summed to obtain the ghost image shown in the main text.

%%%%%%%%%%%%%%%%%%%%%%%%%%  S3: image evaluation  %%%%%%%%%%%%%%%%%%%%%%%%%%
\section{Image evaluation}\label{sec: image evaluation}

\subsection{Resolution}\label{sec: resolution}

The cross section in Fig.~3(c) of the main text is obtained by summing the coincidences of the summed ghost image along the slits, after correcting for a small 3.4$^\circ$ tilt. The summation is restricted to the central part of the slits and excludes their ends, where the signal fades because of the limited field of view potentially distorting the profile. In a linear, spatially invariant intensity imaging system, the response to a point-like object is described by the point-spread function (PSF). The image of an extended object is thus given by the convolution of its intensity transmission function with the PSF. We approximate the effective point-spread function by a Gaussian with the width of $\sigma_\mathrm{PSF}$, accounting for the combined blurring arising from the finite width of the photon-pair position correlations, the imaging optics, and the detector response. Convolving the transmission profile of two rectangular slits, each of width $w$ and separated by a gap of width $w$, with the Gaussian PSF gives
\begin{equation}
I(y) = I_0 + \sum_{k=1}^{2} \frac{A_k}{2}\left[\mathrm{erf}\!\left(\frac{y - y_k + w/2}{\sqrt{2}\,\sigma_\mathrm{PSF}}\right) - \mathrm{erf}\!\left(\frac{y - y_k - w/2}{\sqrt{2}\,\sigma_\mathrm{PSF}}\right)\right],
\label{eq:slit_model}
\end{equation}
where $y_1$ and $y_2 = y_1 + 2w$ are the slit centers, $A_k$ is the signal of the fully transmitting slit $k$ and $I_0$ is a constant offset. Each term in the sum represents the convolution of a rectangular slit with the Gaussian PSF, yielding a difference of two error functions that describes the blurring of the slit edges. To account for the slightly non-uniform illumination, the two slits are fitted with independent amplitudes $A_1$ and $A_2$, which differ by about 10\,\%, while sharing the same width, separation, and PSF width. A fit with a common height for both slits yields the same values within their uncertainties, and fitting each slit individually yields consistent point-spread function widths for both slits.

\subsection{Signal-to-noise and contrast-to-noise ratio}\label{sec: snr cnr}

The signal-to-noise ratio (SNR) and the contrast-to-noise ratio (CNR) of the ghost images in the main text are evaluated on blocks of $3 \times 3$ pixels to reduce statistical fluctuations without significantly affecting the spatial resolution of the image, given the blur width of 10.3 pixels in the detector plane. The blocks are divided into two regions: an open region at the centers of the slits and a blocked region in the opaque areas around and between them. The SNR quantifies how well the transmitted signal can be distinguished from statistical noise. We define the $\mathrm{SNR}_b$ of an individual block $b$ and the overall SNR of the image as
\begin{equation}
\mathrm{SNR}_b = \frac{C_b}{\sigma_b},
\qquad
\mathrm{SNR} = \mathrm{median}\left(\mathrm{SNR}_b\right),
\label{eq:snr}
\end{equation}
where $C_b$ is the number of background-subtracted coincidences and $\sigma_b$ is the corresponding statistical uncertainty, accounting for both the Poisson noise of the detected coincidences and the uncertainty of the background estimate. The median is taken over all blocks within the open region to reduce the influence of unusually high or low individual SNR values.

While the SNR characterizes the statistical significance of the detected signal, the CNR describes how clearly the slits can be distinguished from the opaque parts of the object. It is defined as
\begin{equation}
\mathrm{CNR} = \frac{\langle I \rangle_\mathrm{open} - \langle I \rangle_\mathrm{blocked}}{\sqrt{\sigma_\mathrm{open}^2 + \sigma_\mathrm{blocked}^2}},
\label{eq:cnr}
\end{equation}
where $I$ denotes the background-subtracted coincidence counts normalized to the number of detected signal photons within each block. The mean $\langle I \rangle$ and standard deviation $\sigma$ of these normalized coincidence counts are evaluated separately for the open and blocked regions.

The fitted slit width yields $w = (0.738 \pm 0.004)$~mm on the detector, corresponding to a measured slit width of $(185 \pm 1)$~$\upmu$m of the object. This result is slightly lower than the ground truth of 198~$\upmu$m. We attribute this to small deviations of the optical elements from their nominal positions, which resulted in an effective magnification of $M = 3.72 \pm 0.02$, slightly below the design value of 4 from Eq.~(1) of the main text. From the fitted width $\sigma_{\mathrm{PSF}}$, the full width at half maximum (FWHM) of the image of a point-like object was determined to be $2\sqrt{2\ln 2}\,\sigma_{\mathrm{PSF}} = 10.3$ pixels, equivalent to $0.56\,\mathrm{mm}$ in the detector plane. Accounting for the measured magnification of $3.72$ yields a corresponding FWHM of $(152 \pm 4)\,\upmu\mathrm{m}$ in the object plane. Structures separated by distances smaller than this characteristic resolution cannot be clearly distinguished. The visibility of the gap between the slits is defined as $V = (I_\mathrm{max} - I_\mathrm{min})/(I_\mathrm{max} + I_\mathrm{min})$, where $I_\mathrm{max}$ and $I_\mathrm{min}$ denote the fitted signal intensities at the slit centers and at the center of the gap, respectively.

%%%%%%%%%%%%%%%%%%%%%%%%%%  S4: laser vs. sunlight  %%%%%%%%%%%%%%%%%%%%%%%%%%
\section{Comparison of laser and sunlight pumping}\label{app: laser vs. sunlight}

\begin{figure}[ht]
    \centering
    \includegraphics[width=\linewidth]{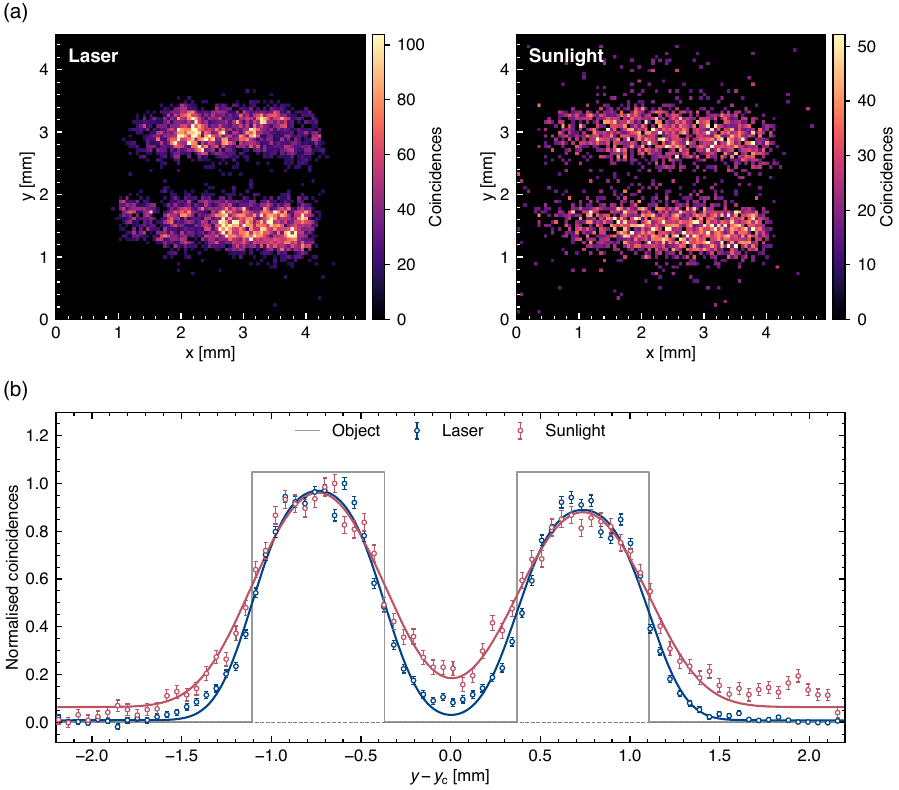}
    \caption{\textbf{Laser vs. sunlight results} (a) Ghost images of the double slit for laser pumping and for sunlight pumping, reconstructed with identical analysis settings. Positions are given on the detector. (b) Tilt-corrected and normalized cross sections through the slits, centered on the middle between the slits ($y_\mathrm{c}$), together with fits of two rectangular slits convolved with a Gaussian and a constant offset (solid lines). The grey line shows the object. The fitted parameters are summarized in Table~\ref{tab:laser_sunlight}.}
    \label{Fig: S5}
\end{figure}

To compare sunlight with a laser as a pump source, the sunlight was replaced by a laser with its spectrum centered at 405~nm with a bandwidth of 0.5~nm and coupled into the same multimode fiber. All other components of the setup, the object and the camera settings, were left unchanged, and the data were analyzed with the same settings as the sunlight data. Figure~\ref{Fig: S5} shows the ghost images and cross sections of both measurements, with the results being summarized in Table~\ref{tab:laser_sunlight}.

With laser pumping, $\sim$78\,900 real coincidences were acquired within 1~min at a pump power of 28.8~$\upmu$W, corresponding to $(45.7 \pm 0.2)$~Hz per $\upmu$W of pump power. With sunlight, the pair rate of $(20.7 \pm 0.7)$~Hz per $\upmu$W amounts to 45\,\% of this value. This difference arises mainly from the finite spectral acceptance bandwidth of the ppKTP crystal, estimated to be 1.5-1.7~nm. While the laser bandwidth lies entirely within it, only $\sim$50\,\% of the 3~nm broad sunlight spectrum contributes to the pair generation. Normalized to the pump power within the spectral acceptance bandwidth of the crystal, the sunlight-pumped source therefore reaches $\sim$85\,\% of the laser-pumped pair rate. We attribute the remaining difference to the broader SPDC spectrum generated by the broadband sunlight pump, which extends into spectral regions where the image intensifier has a lower detection efficiency.

With laser pumping, the resolution of $(104 \pm 2)~\upmu$m in the object plane resolves the gap between the slits with a visibility of 0.94, compared with $(152 \pm 4)~\upmu$m and a visibility of 0.67 for sunlight pumping. The observed blurring is likely due to residual misalignment of the imaging system after it was moved outdoors for the measurements. Both values remain above the limit of 56~$\upmu$m set by the position correlation of the photon pairs.

\begin{table}[htbp]
\centering
\caption{Comparison of the laser-pumped and the sunlight-pumped ghost images of Fig.~\ref{Fig: S5}}
\label{tab:laser_sunlight}
\begin{tabular}{lcc}
\hline
 & Laser & Sunlight \\
\hline
Pump bandwidth (nm) & 0.5 & 3 \\
Pump power ($\upmu$W) & 28.8 & 0.3 \\
Acquisition time (min)& 1 & 160 \\
Real coincidences & $\sim$78\,900 & $\sim$62\,700 \\
Pair rate per pump power (Hz/$\upmu$W) & $45.7 \pm 0.2$ & $20.7 \pm 0.7$ \\
Resolution, FWHM ($\upmu$m) & $104 \pm 2$ & $152 \pm 4$ \\
Visibility & $0.94 \pm 0.01$ & $0.67 \pm 0.01$ \\
\hline
\end{tabular}
\end{table}
\FloatBarrier

\end{document}